\documentclass[pmlr]{jmlr}% new name PMLR (Proceedings of Machine Learning Research)

\usepackage{longtable}% for long tables

\usepackage{booktabs}
\usepackage[load-configurations=version-1]{siunitx} % newer version
\theorembodyfont{\upshape}
\theoremheaderfont{\scshape}
\theorempostheader{:}
\theoremsep{\newline}

\jmlrvolume{1}
\jmlryear{2026}
\jmlrworkshop{Learn2Reg 2026}

\title[Volume-Preserving Deep Registration for Longitudinal PSMA PET/CT]{Keep the Lesion, Move the Body: Volume-Preserving Deep Registration for Longitudinal PSMA PET/CT}

\author{
\Name{Jingru Fu\nametag{\textsuperscript{1--3}}}
\Email{jifu1@mgh.harvard.edu}\\
\Name{Yining Jiao\nametag{\textsuperscript{1--3}}}\\
\Name{Malte Hoffmann\nametag{\textsuperscript{1--3}}}\\
\addr \textsuperscript{1}Department of Radiology, Harvard Medical School, Boston, USA\\
\addr \textsuperscript{2}Department of Radiology, Massachusetts General Hospital, Boston, USA\\
\addr \textsuperscript{3}Athinoula A. Martinos Center for Biomedical Imaging, Charlestown, USA\\
}

\begin{document}

\maketitle

\begin{abstract}
PSMA PET/CT characterizes the whole-body tumor burden of patients with prostate cancer, and changes in PET biomarkers such as metabolic tumor volume and total lesion glycolysis between a baseline and a follow-up scan reflect treatment response. Registering these scans enables lesion-by-lesion comparison, provided that the estimated transform aligns the anatomy without altering lesion volume or uptake. We propose a lesion-preserving registration framework for this task and evaluate it in the Learn2Reg 2026 PSMAReg challenge. After rigid alignment, a dual-stream, coarse-to-fine network predicts a residual diffeomorphic deformation from the CT images, registering a whole-body pair in about 20\,s without deformable per-pair optimization. We constrain the deformation with an inverse-consistency term and a lesion-Jacobian term that penalizes local volume changes within PET lesions. Ablations on held-out subjects show that the inverse-consistency term stabilizes training and that the lesion penalty roughly halves biomarker errors at a small cost in organ overlap. On the challenge test set, our method ranks third in registration accuracy and joint third in deformation regularity, but its comparatively weak biomarker preservation places it seventh of 16 teams overall. A lesion-level analysis on held-out subjects suggests that this weakness relates to lesion visibility: the lesion penalty halves errors for lesions visible on CT but reduces them much less for lesions that CT does not show. Code is available at \url{https://github.com/Fjr9516/amortized-psma-reg}.
\end{abstract}
\begin{keywords}
Medical Image Registration, Deep Learning, PSMA PET/CT, Jacobian Regularization, Learn2Reg
\end{keywords}

\section{Introduction}
\label{sec:intro}

Clinicians use prostate-specific membrane antigen (PSMA) positron emission tomography (PET) and computed tomography (CT) to image the whole-body tumor burden of patients with prostate cancer~\citep{fendler2023psma}. Biomarkers measured from PET, such as the metabolic tumor volume (MTV) and the total lesion glycolysis (TLG), quantify this burden, and their change between a baseline and a follow-up scan indicates how the disease responds to treatment~\citep{larson1999tlg,gafita2019qpsma}. PET shows where the tracer accumulates, while the in-session CT provides anatomical context that is hardly visible in PET. Registering the follow-up CT to the baseline CT establishes spatial correspondence between visits, which enables direct comparison and helps identify which lesions have grown or regressed and where new lesions have appeared. Importantly, registration should not change measured lesion volume or uptake, so that any change in burden reflects disease rather than processing~\citep{fu2026dismorph}. The Learn2Reg 2026 PSMAReg challenge~\citep{hering2022learn2reg,hansen2025learn2reg} poses this problem as deformable registration of longitudinal PET/CT pairs~\citep{jeblick2024psma}, evaluating organ alignment, deformation regularity, and the preservation of MTV and TLG.\footnote{Test-phase results: \url{https://github.com/JHU-MedImage-Reg/Learn2Reg26_PSMA}}

Deformable image registration is an ill-posed inverse problem. Classical methods estimate anatomical correspondence for each image pair by iteratively optimizing an objective that balances image similarity with prior assumptions about plausible deformation~\citep{fischer2008illposed}. With a suitable objective and optimizer, these methods can achieve accurate alignment, but repeatedly warping an image volume and updating a dense deformation field over many iterations often makes them slow~\citep{balakrishnan2019voxelmorph}. Recent GPU-accelerated solvers such as FireANTs parallelize these operations and substantially reduce runtime, making pairwise optimization attractive even for large volumes~\citep{jena2026fireants}. However, successful pairwise optimization depends on empirical choices, such as the similarity measure, regularization strength, and multi-resolution schedule~\citep{avants2011ants}. When representative training data are available, learning-based registration can amortize this optimization across training pairs, enabling direct deformation prediction without parameter tuning at inference time. VoxelMorph, for example, achieves accuracy comparable to established iterative methods on brain MRI while predicting deformations orders of magnitude faster than optimization techniques~\citep{balakrishnan2019voxelmorph}. These methods can generalize to new data when trained on diverse medical images~\citep{tian2024unigradicon}, or even on rich synthetic images~\citep{hoffmann2022synthmorph,fu2025rigid}. At test time, their predictions can also initialize instance-specific optimization for refinement~\citep{balakrishnan2019voxelmorph,tian2024unigradicon,fu2025rigid}.

In longitudinal PET/CT registration, accurate anatomical alignment alone does not ensure preservation of lesion volume and uptake. We therefore develop a \emph{lesion-preserving} registration framework for longitudinal PSMA PET/CT.\footnote{Code available at: \url{https://github.com/Fjr9516/amortized-psma-reg}}
Our contributions are:
\begin{itemize}
\item An efficient registration framework for longitudinal PSMA PET/CT that combines rigid alignment with amortized diffeomorphic registration, requiring about 20 seconds per whole-body pair.
\item A lesion-specific volume-preservation objective that leverages PET lesion masks during training only, reducing biomarker errors while maintaining comparable anatomical alignment.
\item Experimental analysis of registration accuracy, deformation regularity, and biomarker preservation, revealing the importance of inverse consistency for training stability and that the benefit of the lesion penalty is associated with lesion visibility on CT.
\end{itemize}

\begin{figure}[p]
\centering
\includegraphics[width=\linewidth,height=0.6\textheight,keepaspectratio]{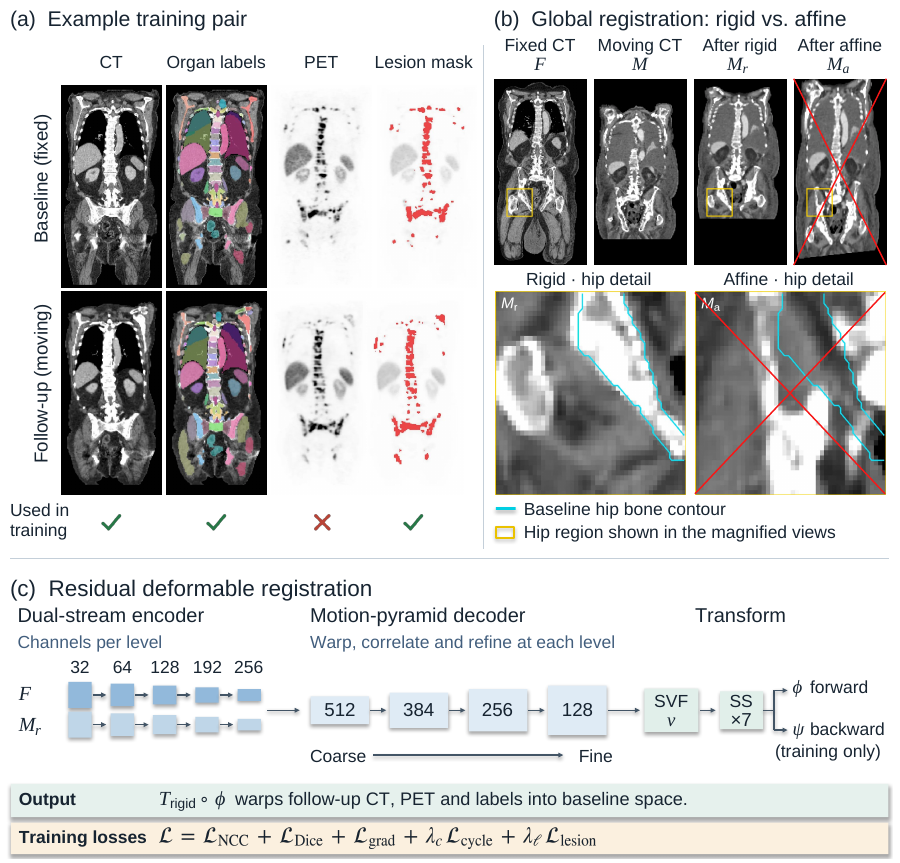}
\caption{\textbf{Method overview.} (a)~An example training pair with CT, organ labels, PET, and PET lesion mask at baseline and follow-up. Training uses the CT images, organ labels of both time points and a lesion mask, but not the PET images. (b)~Rigid and affine registration of the moving follow-up CT ($M$) to the fixed baseline CT ($F$) yield $M_r$ and $M_a$, respectively. We choose rigid alignment; affine alignment distorts the anatomy because of field-of-view differences. Yellow boxes mark the hip region enlarged below. (c)~A dual-stream encoder extracts features from $F$ and $M_r$. A coarse-to-fine decoder predicts a stationary velocity field (SVF) and integrates it by \textit{scaling and squaring} (SS) into a residual non-rigid deformation. Training uses the forward transform $\phi$ and backward transform $\psi$. We optimize CT image similarity ($\mathcal{L}_{\mathrm{NCC}}$), organ-label overlap ($\mathcal{L}_{\mathrm{Dice}}$), smoothness ($\mathcal{L}_{\mathrm{grad}}$), forward-backward consistency ($\mathcal{L}_{\mathrm{cycle}}$), and volume preservation inside the warped lesions ($\mathcal{L}_{\mathrm{lesion}}$).}
\label{fig:overview}
\end{figure}

\section{Methods}
\label{sec:methods}

Figure~\ref{fig:overview} provides an overview of our method. To account for global pose differences and local anatomical variations, we rigidly align the follow-up CT to the baseline CT, followed by a neural network predicting a residual deformation (Sec.~\ref{sec:rigid}--\ref{sec:network}). We denote the rigid and residual transforms as  $T_{\mathrm{rigid}}$ and $\phi$, respectively, and compose them as $T_{\mathrm{rigid}} \circ \phi$. We drive registration with the CT pair alone, leveraging its richer anatomical information and shared coordinates with PET. To encourage lesion-volume preservation without requiring PET at inference time, we incorporate PET lesion masks into a Jacobian penalty during training (Sec.~\ref{sec:objective}). The network operates at full resolution, predicts forward and backward deformations during training, and uses no per-pair deformable optimization at test time.

\subsection{Rigid Alignment}\label{sec:rigid}
We first remove global positional differences before learning residual deformations. Following the challenge preprocessing, we remove the patient table in the CT scans using slice-wise connected-component body extraction, clip the CT to $[-300,300]$\,HU, and rescale it to $[0,1]$. We then estimate a rigid transform with ANTs~\citep{avants2011ants} between the CT scans downsampled by a factor of two, optimizing Mattes mutual information. We choose rigid over affine alignment because large field-of-view (FOV) differences between scans drive naive affine registration toward implausible scaling and shear (Figure~\ref{fig:overview}(b)). We compare both in ablation experiments in Section~\ref{sec:ablation}.

\subsection{Deformable Registration Network}\label{sec:network}
We use a neural registration network to correct the remaining non-rigid misalignment. It takes the rigidly aligned moving CT ($M_r$) and the fixed CT ($F$) at full resolution and predicts a residual deformation $\phi = \mathrm{id} + u$, where $u$ is a displacement field. Each decoder level predicts a stationary velocity field (SVF) $v$~\citep{dalca2019unsupervised}, which we integrate into a diffeomorphic displacement field by \textit{scaling and squaring}~\citep{arsigny_log-euclidean_2006} and compose onto the current estimate. In training, we also predict a backward deformation $\psi$ by swapping the encoded features of the moving and fixed images. Estimating both fields enables an inverse-consistency loss~\citep{kim2021cyclemorph} that constrains the solution space to more plausible warps; without it, training collapses in our ablation (Section~\ref{sec:ablation}).

\subsubsection{Architecture}
We adopt a coarse-to-fine motion-pyramid architecture~\citep[Figure~\ref{fig:overview}(c)]{jian2024rethink}. An encoder with shared weights separately extracts feature maps from $F$ and $M_r$ at five resolutions. At each of the four decoder levels, from coarse to fine, we warp the moving features with the current displacement field and compute a local correlation volume: for each voxel, the dot products between its fixed feature vector and the warped moving feature vectors within a cubic window of radius $r$ voxels, that is, at $(2r+1)^3$ positions. At the coarsest level, where displacements can still be large, we correlate with all voxels instead; at the finer levels, we use $r=3$, 2, and 1. These scores indicate where corresponding features lie. At each level, we concatenate them with the fixed features and the upsampled decoder features of the coarser level; the moving features enter only through the correlation volume. Convolutional blocks then predict the SVF that refines the displacement field.

\subsubsection{Training Objective}\label{sec:objective}
We train the network by combining an image-similarity term, an organ-overlap term, two regularizers, and a lesion-volume term:
\begin{equation}
  \mathcal{L} = \mathcal{L}_{\mathrm{NCC}} + \mathcal{L}_{\mathrm{Dice}}
              + \mathcal{L}_{\mathrm{grad}} + \lambda_{c}\mathcal{L}_{\mathrm{cycle}}
              + \lambda_{\ell}\mathcal{L}_{\mathrm{lesion}}
\end{equation}
We weight $\mathcal{L}_{\mathrm{NCC}}$, $\mathcal{L}_{\mathrm{Dice}}$, and $\mathcal{L}_{\mathrm{grad}}$ equally and select $\lambda_c$ and $\lambda_\ell$ on the held-out split (Section~\ref{sec:ablation}). The two regularizers play different roles: $\mathcal{L}_{\mathrm{grad}}$ encourages locally smooth displacements, whereas $\mathcal{L}_{\mathrm{cycle}}$ couples the forward and backward deformations so that they invert each other, which smoothness alone does not enforce. Here, $\mathcal{L}_{\mathrm{NCC}}$ is the negative local normalized cross-correlation (NCC) computed in a $9^3$ window. The term $\mathcal{L}_{\mathrm{Dice}}$ is a soft Dice loss between the warped moving and the fixed one-hot organ labels over 16 organ classes drawn per iteration uniformly at random, without replacement, from those present in the fixed label map. Sampling limits the memory needed for full-resolution one-hot labels, and over many iterations all classes contribute.
We use the regularizer $\mathcal{L}_{\mathrm{grad}} = \langle\lVert\nabla u\rVert^2\rangle_\Omega$~\citep{balakrishnan2019voxelmorph}, where $\langle\cdot\rangle_\Omega$ denotes the mean over voxels. The term $\mathcal{L}_{\mathrm{cycle}}$ encourages symmetric inverse consistency: composing the forward with the backward field, and vice versa, should return the identity, so we minimize the squared norm of the residual displacement of both round-trip compositions, $\mathcal{L}_{\mathrm{cycle}} = \tfrac{1}{2}\big( \big\langle \lVert \psi\circ\phi - \mathrm{id} \rVert_2^2 \big\rangle_\Omega + \big\langle \lVert \phi\circ\psi - \mathrm{id} \rVert_2^2 \big\rangle_\Omega \big)$.

\paragraph{Lesion-Jacobian penalty.}
The MTV and TLG percent errors measure how much a warp changes a lesion's voxel count and summed uptake, both driven by local volume change inside the lesion. Following established volume-preservation and local-rigidity penalties~\citep{rohlfing2003volume,staring2007rigidity}, we therefore penalize volume change inside the lesion mask $\Omega_\ell$, which we obtain by warping the binary follow-up PET lesion mask with the current $\phi$ using trilinear interpolation and thresholding it at 0.1 to include partially covered boundary voxels. Letting $J_\phi = \nabla\phi$ denote the Jacobian of $\phi$, the penalty is
\begin{equation}
  \mathcal{L}_{\mathrm{lesion}} = \frac{1}{|\Omega_\ell|}\sum_{x\in\Omega_\ell}\big(\det J_\phi(x) - 1\big)^2 .
  \label{eq:lesion}
\end{equation}

When $\Omega_\ell$ is empty, we set $\mathcal{L}_{\mathrm{lesion}}=0$.

\subsection{Data Augmentation}\label{sec:aug}

\begin{figure}[!t]
\centering
\includegraphics[width=\linewidth]{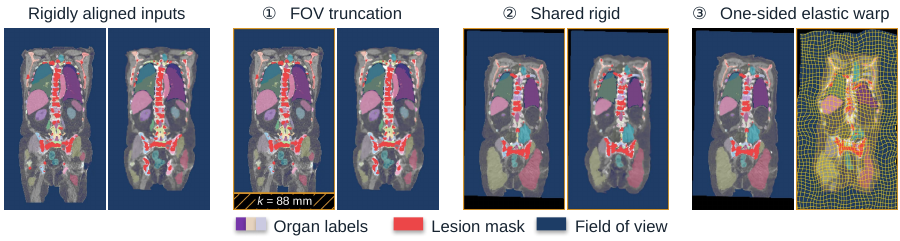}
\caption{Three-stage data augmentation on one training pair (CT with organ labels and lesion mask). From left to right: the rigidly aligned input pair, then the pair after each cumulative stage: (1) FOV truncation zeros a slab at one $z$-end of one image; (2) a shared rigid transform moves both images identically; (3) an elastic deformation warps one image (grid exaggerated sixfold for visibility).}
\label{fig:augmentation}
\end{figure}

We augment training pairs using a three-stage strategy (Figure~\ref{fig:augmentation}):

\emph{i) FOV truncation.} Baseline and follow-up scans in the provided training set often cover different extents along the superior-inferior $z$-axis. When we compare the $z$-range of organ-labeled voxels in the fixed and in the rigidly moved follow-up label maps, we find that 77\% of pairs differ by more than 10\,mm at one end, with a 90\textsuperscript{th} percentile of 88\,mm at the lower end. Accordingly, with probability $p_t = 0.75$ we zero a slab of size 10--90\,mm, sampled uniformly at a random $z$-end of either image, and apply it to the CT scan and corresponding label map.

\emph{ii) Shared rigid transform.} With probability $p_r = 0.5$, we apply one random rigid transform identically to both images, with rotations and translations sampled up to the 90\textsuperscript{th} percentile of the pose differences between training pairs measured with ANTs, that is, up to $3.6^\circ$ and 50\,mm per axis. 

\emph{iii) Elastic deformation.} With probability $p_e = 0.3$, we apply a random elastic deformation to one image. We draw per-voxel offsets uniformly from $[-1,1]$ voxels along each axis, smooth them with a Gaussian of standard deviation $\sigma\in[8,12]$ voxels, and multiply them by a factor in $[50,150]$, to introduce non-rigid variations during training.

\subsection{Implementation Details}\label{sec:impl}
We use encoder channels 32/64/128/192/256 and decoder channels 512/384/256/128 over four levels, $3^3$ kernels, instance normalization, and LeakyReLU activation with a negative slope of 0.2, for about 80.2\,M trainable parameters. We train with Adam at a constant learning rate of $10^{-4}$, batch size 1, for 100 iterations per epoch. We monitor the sampled Dice on a 20\% subset of training subjects, as an in-sample proxy. We train in warm-started stages, adding one term at a time: (i) from scratch without $\mathcal{L}_{\mathrm{grad}}$ and $\mathcal{L}_{\mathrm{lesion}}$, (ii) with $\mathcal{L}_{\mathrm{grad}}$, (iii) with both $\mathcal{L}_{\mathrm{grad}}$ and $\mathcal{L}_{\mathrm{lesion}}$, for up to 1000, 500, and 1000 epochs, with early stopping on the in-sample Dice with a patience of 100 epochs in stages (i) and (ii); (iv) after correcting an interpolation-convention mismatch in our warping layer, we continue stage (iii) for 500 epochs and submit its last checkpoint.

\section{Experiments}
\label{sec:experiments}
We evaluate our method in three experiments. First, we report the organizers' evaluation of our submitted model on the hidden test set (Section~\ref{sec:test}). Second, we ablate the cycle and lesion terms on held-out subjects to measure what each contributes (Section~\ref{sec:ablation}). Third, we analyze why the benefit of the lesion term transfers only partly to new subjects, by relating per-lesion errors to lesion visibility on CT (Section~\ref{sec:lesiongen}).

\subsection{Data and Pairing}\label{sec:data}
The challenge~\citep{hering2022learn2reg,hansen2025learn2reg} provides training PET/CT images from the PSMA-PET-CT-Lesions dataset~\citep{jeblick2024psma} with $192\times192\times288$ voxels of size $2.73\times2.73\times3.27$\,mm. It includes 117-class CT organ labels and binary PSMA-PET lesion labels, generated with TotalSegmentator~\citep{wasserthal2023totalsegmentator} and by manual segmentation, respectively (Figure~\ref{fig:overview}(a)). We pair each baseline image, which serves as the fixed image, with every follow-up image of the same subject as the moving image. Of the 146 subjects, 114 have one follow-up and 32 have two to six, which yields a total of 202 pairs. For the ablation experiments, we further split the training subjects 80\%/20\% into 117 subjects with 161 pairs for training and 29 subjects for held-out evaluation, to analyze what each loss term contributes (Section~\ref{sec:ablation}).

\begin{table}[!t]
\caption{Test-set results of the top six teams and ours (organizer-computed). Dice: mean organ overlap after registration on CT and PET; MTV and TLG: median registration-induced change in metabolic tumor volume and total lesion glycolysis; NDV: mean percentage of non-diffeomorphic (folded) volume. Comp.: component score, with the team's rank among all 16 teams in parentheses. \textbf{Bold}, \underline{underlined}, \textit{italic}: first, second, third among the listed teams. $\uparrow$/$\downarrow$: higher/lower is better.}
\label{tab:test}
\centering
\scriptsize
\setlength{\tabcolsep}{3pt}
\begin{tabular}{lc ccc ccc cc}
\toprule
 & & \multicolumn{3}{c}{Accuracy (40\%)} & \multicolumn{3}{c}{Biomarker (40\%)} & \multicolumn{2}{c}{Regularity (20\%)} \\
\cmidrule(lr){3-5}\cmidrule(lr){6-8}\cmidrule(l){9-10}
Rank & Score & Comp. & CT Dice & PET Dice & Comp. & MTV & TLG & Comp. & NDV \\
 & $\uparrow$ & $\uparrow$ & $\uparrow$ & $\uparrow$ & $\uparrow$ & (\%) $\downarrow$ & (\%) $\downarrow$ & $\uparrow$ & ($10^{-3}$\%) $\downarrow$ \\
\midrule
1 & \textbf{71.4} & \underline{0.766 (2)} & \textit{0.8303} & \underline{0.6101} & \textbf{0.750 (1)} & \textbf{1.78} & \textbf{1.39} & \textbf{0.563 (1)} & \textbf{0.76} \\
2 & \underline{37.3} & \textbf{0.891 (1)} & \underline{0.8316} & \textbf{0.6278} & 0.156 (9) & 5.37 & 5.35 & \textit{0.375 (3)} & 3.16 \\
3 & \textit{35.6} & 0.547 (5) & \textbf{0.8323} & 0.5985 & 0.188 (8) & \textit{3.41} & \textit{3.24} & \underline{0.547 (2)} & \underline{0.92} \\
4 & 33.4 & 0.359 (6) & 0.8158 & 0.5979 & \underline{0.359 (2)} & 4.02 & 3.46 & 0.250 (11) & 27.3 \\
5 & 31.3 & 0.313 (9) & 0.8129 & 0.5908 & \textit{0.313 (3)} & 3.52 & 4.21 & 0.313 (7) & 18.0 \\
6 & 28.1 & 0.281 (10) & 0.7823 & 0.5843 & 0.281 (4) & \underline{1.97} & \underline{1.98} & 0.281 (8) & \textit{1.03} \\
\midrule
7 (ours) & 26.9 & \textit{0.656 (3)} & 0.8218 & \textit{0.6069} & 0.094 (11) & 6.54 & 7.99 & \textit{0.375 (3)} & 8.5 \\
\midrule
8--16 & \multicolumn{9}{l}{9 further teams, scores 26.6--6.3} \\
\bottomrule
\end{tabular}
\end{table}

\subsection{Metrics}
\label{sec:metrics}
The challenge scores CT alignment using the Dice overlap score of organ labels from two segmentation models, TotalSegmentator and VISTA3D~\citep{he2025vista3d}, and the 95\textsuperscript{th}-percentile Hausdorff distance (HD95) of the TotalSegmentator labels. It measures PET alignment using Dice and HD95 on 13 organ groups with physiological uptake. It evaluates biomarker preservation using MTV and TLG percent errors~\citep{larson1999tlg}, and deformation regularity using the percentage of non-diffeomorphic volume (NDV) inside the body~\citep{liu2024finite}. To rank the teams, the organizers compare every pair of teams on each metric across the 80 test patients with a one-sided Wilcoxon signed-rank test, with Holm correction over all comparisons; NDV differences below 0.005\% count as equal. A team's score for a metric is its number of significant wins plus one, divided by the number of teams. The organizers average the metric scores within each of the accuracy, biomarker-preservation, and regularity components and combine the three component scores as a weighted geometric mean with weights 40\%, 40\%, and 20\%, multiplied by 100. Because an identity transform preserves the biomarkers perfectly while leaving the organs misaligned, they cap the biomarker and regularity component scores at the accuracy component score.

For the ablation experiments (Section~\ref{sec:ablation}), we use the same metrics except PET alignment, because the organ-group labels it requires are not available for the training data. We rank the ablation models against each other in the same way on the 29 held-out subject in place of the test subjects, so these scores are relative to the compared models and not comparable to the challenge scores.

\subsection{Test-Phase Performance}
\label{sec:test}

\paragraph{Setup.} We train our submitted model on all 202 training pairs (Section~\ref{sec:impl}) and submit it as a container to the organizers, who run it on a hidden test set of 80 patients from an independent cohort, registering each pair in both directions, and compute all metrics.
Table~\ref{tab:test} summarizes our test-phase results.

\paragraph{Method comparison.} Without any per-pair optimization, our method ranks third on three of the reported metrics: the accuracy component, PET Dice, and, tied, the regularity component. Our CT Dice ranks fifth, and both Dice scores are within 0.021 of the best team, well above the organizer baseline ConvexAdam~\citep{siebert2025convexadam}. Overall, we place seventh of 16 teams with a score of 26.9 and a 95\% bootstrap rank interval of 4--12.
By mean NDV of $8.5\times10^{-3}$\,\% alone we rank eleventh; the component counts significant wins in per-patient comparisons and treats differences below 0.005\% as equal, so it does not follow the mean.
Biomarker preservation is our weak point: our biomarker component score ties for eleventh, and our median MTV and TLG errors are 2.4 and 2.9 times those of ConvexAdam and 3.7 and 5.7 times those of the winner. Because the overall score is a geometric mean with 40\% weight on this component, the low biomarker score limits our overall score most.

\paragraph{Runtime.} Our pipeline uses no per-pair optimization. End-to-end registration takes about 20\,s on average and at most 22.2\,s over the 20 validation pairs on one NVIDIA Quadro RTX 8000 GPU with four CPU cores, excluding the one-time loading of the network, well within the challenge's 90\,s time budget. The network forward pass takes only 3--4\,s. Most of the remaining time goes to loading and preprocessing both CT scans and to writing the displacement field to disk; estimating the rigid transform with ANTs, warping the follow-up CT, and composing the fields take a few seconds. Instance-specific optimization can improve biomarker preservation further but takes longer: the winning method registers each pair with a fast iterative solver, applies a volume-preserving correction to each lesion component, and relies on parallel computation to stay within the time budget~\citep{dey2026registration}. Given its accuracy and speed, our method could serve as a baseline for future learning-based approaches or provide an initial deformation for such instance-specific refinement.

\subsection{Ablations}
\label{sec:ablation}

\begin{figure}[!t]
\centering
\includegraphics[width=\linewidth]{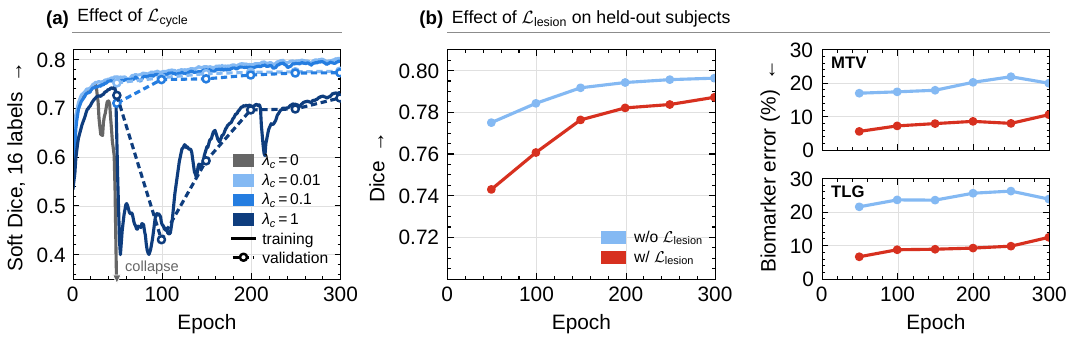}
\caption{Ablations on the 29 held-out subjects. (a) Soft training Dice (lines, 5-epoch average) and validation Dice on the held-out subjects (circles, every 50 epochs) for each $\lambda_c$. Training without $\mathcal{L}_{\mathrm{cycle}}$ ($\lambda_c=0$) collapses after about 50 epochs. (b) Mean Dice, MTV error, and TLG error on the held-out subjects without and with $\mathcal{L}_{\mathrm{lesion}}$. Training with $\mathcal{L}_{\mathrm{lesion}}$ roughly halves the MTV and TLG errors at a small cost in Dice.}
\label{fig:ablation}
\end{figure}

\begin{table}[!t]
\caption{Held-out scores at the final epoch of the ablation models and of our submitted model. MTV and TLG: median percentage errors; other metrics: means. $\times$: term not used. \textbf{Bold}, \underline{underlined}, \textit{italic}: first, second, third among the ablation models that do not collapse. $^\dagger$Trained on all training pairs, including the 29 validation subjects (in-sample), with $\lambda_c=0.01$, $\lambda_\ell=1$, data augmentation, and longer, staged training (Section~\ref{sec:impl}); for reference only. $\uparrow$/$\downarrow$: higher/lower is better.}
\label{tab:ablation}
\centering
\scriptsize
\setlength{\tabcolsep}{3pt}
\begin{tabular}{cc c ccc ccc cc}
\toprule
 & & & \multicolumn{3}{c}{Accuracy (40\%)} & \multicolumn{3}{c}{Biomarker (40\%)} & \multicolumn{2}{c}{Regularity (20\%)} \\
\cmidrule(lr){4-6}\cmidrule(lr){7-9}\cmidrule(l){10-11}
$\lambda_c$ & $\mathcal{L}_{\mathrm{lesion}}$ & Score & Comp. & Dice & HD95 & Comp. & MTV & TLG & Comp. & NDV \\
 & & $\uparrow$ & $\uparrow$ & $\uparrow$ & (mm) $\downarrow$ & $\uparrow$ & (\%) $\downarrow$ & (\%) $\downarrow$ & $\uparrow$ & ($10^{-3}$\%) $\downarrow$ \\
\midrule
$\times$ & $\times$ & 16.7 & 0.17 & 0.454 & 22.5 & 0.17 & 2.4 & 1.8 & 0.17 & 300 \\
0.01 & $\times$ & \underline{33.3} & \textbf{0.67} & \textbf{0.796} & \textbf{7.04} & \textit{0.17} & 13.2 & 18.4 & 0.33 & \textit{1.6} \\
0.1 & $\times$ & \textit{31.6} & \underline{0.58} & \underline{0.794} & \underline{7.09} & \textit{0.17} & \textit{10.9} & \textit{12.8} & 0.33 & \textbf{0.02} \\
1 & $\times$ & \underline{33.3} & 0.33 & 0.749 & 8.59 & \underline{0.33} & \textbf{3.5} & \textbf{4.0} & 0.33 & \underline{0.04} \\
\midrule
0.01 & $\checkmark$ & \textbf{46.1} & \textit{0.50} & \textit{0.787} & \textit{7.21} & \textbf{0.50} & \underline{4.8} & \underline{6.9} & 0.33 & 1.9 \\
\midrule
\multicolumn{2}{c}{Submitted$^\dagger$} & 60.8 & 1.00 & 0.837 & 5.87 & 0.50 & 2.4 & 3.0 & 0.33 & 0.75 \\
\bottomrule
\end{tabular}
\end{table}

\paragraph{Setup.} We train ablation models from scratch on 80\% of the training subjects and evaluate them on the held-out 20\% of subjects from the training set. We train a baseline model with $\mathcal{L}_{\mathrm{NCC}}$, $\mathcal{L}_{\mathrm{Dice}}$, and $\mathcal{L}_{\mathrm{grad}}$. We then add $\mathcal{L}_{\mathrm{cycle}}$ with $\lambda_c\in\{0.01,0.1,1\}$ to test its effect on training stability and accuracy, and finally add $\mathcal{L}_{\mathrm{lesion}}$ with $\lambda_\ell=1$ on top of the best cycle setting to test whether it reduces the biomarker errors. We train all ablation models for 300 epochs without data augmentation. Figure~\ref{fig:ablation} shows the training curves and the scores on the held-out validation subjects every 50 epochs, and Table~\ref{tab:ablation} compares the validation scores at the final epoch. For reference, Table~\ref{tab:ablation} also includes our submitted model; we train it on all training pairs, including the validation subjects, so its scores are in-sample and not directly comparable to those of the ablation models. Additionally, the submitted model differs from the ablation models in its data augmentation and longer, staged training.

\paragraph{Rigid vs.\ affine initialization.} On all 202 training pairs, rigid alignment yields a higher mean Dice overlap across the TotalSegmentator organ labels than affine alignment, 0.547 vs.\ 0.530, and a lower mean MTV error, 1.3\% vs.\ 3.9\%.

\paragraph{Effect of $\mathcal{L}_{\mathrm{cycle}}$.}
Without the cycle term ($\lambda_c=0$), training collapses after about 50 epochs (Figure~\ref{fig:ablation}(a)). At the final epoch, this model folds over 100 times as much of the body volume as the other models, so its low biomarker errors do not reflect useful registration. With $\lambda_c=0.01$ and $0.1$, training remains stable and the validation scores improve steadily; with $\lambda_c=0.01$, the model reaches a slightly higher Dice of 0.796 vs.\ 0.794 (Wilcoxon signed-rank $p=0.02$), whereas $\lambda_c=0.1$ yields a lower NDV of $1.9\times10^{-5}$ vs.\ $1.6\times10^{-3}$\%. With $\lambda_c=1$, the training Dice drops sharply twice and recovers only partly; the validation Dice at the final epoch is 0.749. This model has the lowest biomarker errors among the models that do not collapse, but it has a lower accuracy component score of 0.33 (Table~\ref{tab:ablation}). The drops may stem from noisy training pairs, such as pairs with large FOV differences, which contain regions where no correspondence exists. The network may predict large velocities that $\mathcal{L}_{\mathrm{grad}}$ alone does not prevent, since it encourages smoothness but does not limit displacement magnitude. The cycle term penalizes such fields when the backward transform cannot invert them. However, the cycle term is a squared displacement without an upper bound, so with a large weight such as $\lambda_c=1$, a few such pairs can dominate the training gradient.

\paragraph{Effect of $\mathcal{L}_{\mathrm{lesion}}$.}
Adding $\mathcal{L}_{\mathrm{lesion}}$ roughly halves the mean biomarker errors throughout training (Figure~\ref{fig:ablation}(b)). At the final epoch, it reduces the median MTV and TLG errors from 13.2\% to 4.8\% and from 18.4\% to 6.9\% (Table~\ref{tab:ablation}; both $p<0.001$, lower on 22 of 29 subjects). This improvement comes at a small cost in Dice overlap: the Dice drops from 0.796 to 0.787 and the HD95 rises from 7.04 to 7.21\,mm. Overall, adding $\mathcal{L}_{\mathrm{lesion}}$ gives the highest overall score among the ablation models, and our submitted model uses the same loss weights, $\lambda_c=0.01$ and $\lambda_\ell=1$.
Still, the benefit is smaller on new subjects than on the subjects seen in training. On the 161 training pairs, adding $\mathcal{L}_{\mathrm{lesion}}$ reduces the median MTV and TLG errors from 8.6\% and 12.1\% to 1.6\% and 1.7\%, well below the 4.8\% and 6.9\% on the held-out subjects. Since the network relies on CT alone, we hypothesize that the effectiveness of lesion-specific regularization may be associated with lesion visibility on CT, and we test this in Section~\ref{sec:lesiongen}.

\begin{figure}[!t]
\centering
\includegraphics[width=\linewidth]{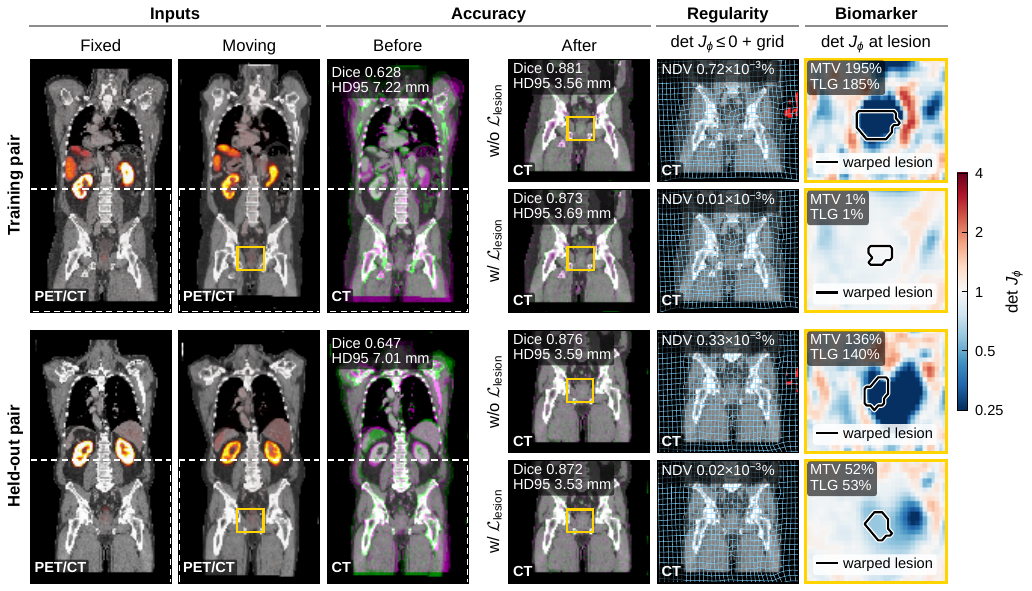}
\caption{Example registrations of a training pair (top) and a held-out pair (bottom) by the ablation models without and with $\mathcal{L}_{\mathrm{lesion}}$. Inputs: baseline (fixed) and follow-up (moving) CT, shown with PET overlay. Accuracy: CT with voxels labeled only in the baseline (magenta) or only in the follow-up (green); labels agree elsewhere. Regularity: voxels with $\det J_\phi\le0$ projected along the anterior--posterior axis (red), on the deformed grid of the slice. Biomarker: $\det J_\phi$ around the lesion (log scale; blue enlarges the warped image) and the warped follow-up lesion (black). Dashed box: region of the After and Regularity panels; solid box: region of the Biomarker panels. Numbers are the scores for each pair.}
\label{fig:lesion}
\end{figure}

\paragraph{Example pairs.} In Figure~\ref{fig:lesion}, we compare how the ablation models without and with $\mathcal{L}_{\mathrm{lesion}}$ register a representative training pair and a held-out pair. In both pairs, the two models align the CTs similarly well, with Dice above 0.872. The fields are nearly free of folding, with NDV below $10^{-3}$\,\%; the few folded voxels lie at the edge of the field of view. The models differ at the lesion. In the training pair, without $\mathcal{L}_{\mathrm{lesion}}$, the Jacobian determinant $\det J_\phi$, the local volume change of the deformation, is well below 1 around the lesion, and the warp enlarges the lesion from 91 to 379 voxels, giving MTV and TLG errors of 195\% and 185\%. With $\mathcal{L}_{\mathrm{lesion}}$, $\det J_\phi$ is close to 1, and both errors reduce to about 1\%. In the held-out pair, the effect is smaller: the lesion grows from 80 to 190 voxels without and to 122 voxels with $\mathcal{L}_{\mathrm{lesion}}$, and the errors drop from 136\% and 140\% to 52\% and 53\%. This lesion lies in the prostate, which is 1.4 times larger in the baseline CT than in the follow-up CT; aligning the follow-up with the baseline enlarges the prostate, and the lesion inside it grows with it.

\subsection{Lesion-Level Generalization}
\label{sec:lesiongen}

\begin{figure}[!t]
\centering
\includegraphics[width=\linewidth]{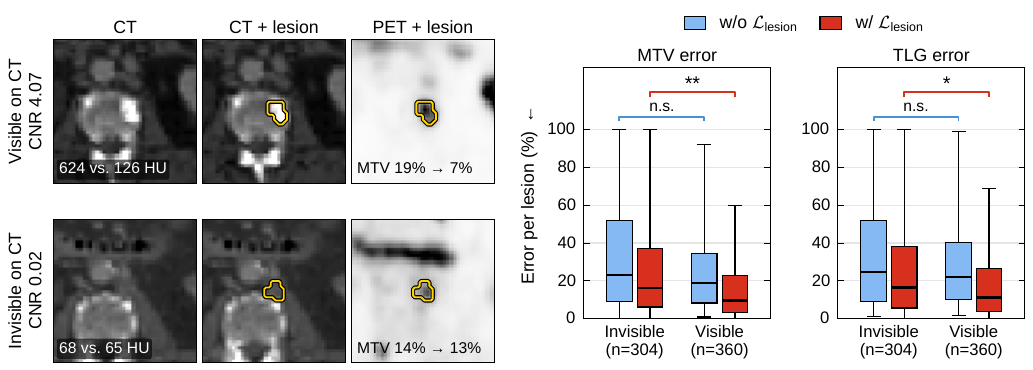}
\caption{CT visibility of held-out lesions and their errors without and with $\mathcal{L}_{\mathrm{lesion}}$. Left: two follow-up lesions, each on the axial slice of its largest extent. Top: a visible lesion in the L2 vertebral body. Bottom: an invisible soft-tissue lesion anterior to the spine. Numbers: mean HU inside the lesion vs.\ in a shell around it, and the lesion's MTV error without $\to$ with $\mathcal{L}_{\mathrm{lesion}}$. Right: per-lesion MTV and TLG errors of 664 lesions from 10 held-out subjects, split by CT visibility (contrast-to-noise ratio $\geq1$). Boxes: quartiles; whiskers: 5\textsuperscript{th}--95\textsuperscript{th} percentiles. Welch's $t$-test on $\log(1+\mathrm{error})$, invisible vs.\ visible: *~$p<0.01$, **~$p<0.001$, n.s.\ otherwise.}
\label{fig:ctvis}
\end{figure}

\paragraph{Motivation and setup.} As on the held-out subjects, scores on the test set are lower than on the training subjects: our submitted model reaches median MTV and TLG errors of 2.4\% and 3.0\% on the 29 validation subjects, which it sees during training, but 6.5\% and 8.0\% on the unseen test set. We use only the CT pair for training and inference, because the in-session CT shares its coordinate system with the PET and shows more anatomical structure for establishing correspondence. This choice assumes that the network can locate lesions on CT. To test whether this assumption limits generalization, we randomly draw 10 of the 25 held-out subjects with follow-up lesions and split their 664 lesion components by their contrast-to-noise ratio (CNR) on the follow-up CT. We define the CNR as the absolute difference between the mean HU inside the lesion and in a shell 1--4 voxels around it, divided by the standard deviation in the shell.

\paragraph{Effect of CT visibility.} Classifying lesions with a CNR $\geq1$ as visible, we obtain 360 visible and 304 invisible lesions (Figure~\ref{fig:ctvis}). Without $\mathcal{L}_{\mathrm{lesion}}$, the two groups have similar errors, with median MTV errors of 18.9\% vs.\ 23.2\% and median TLG errors of 21.9\% vs.\ 24.7\% (Welch's $t$-test on $\log(1+\mathrm{error})$, $p=0.10$ and $0.39$). With $\mathcal{L}_{\mathrm{lesion}}$, the errors of the visible lesions halve to 9.5\% and 11.2\%, whereas those of the invisible lesions drop only to 16.3\% and 16.4\% ($p<0.001$ and $p=0.003$). These results support the hypothesis that $\mathcal{L}_{\mathrm{lesion}}$ helps mostly where CT shows the lesion. Since PET shows the lesions directly, future work could add it as an input to close part of this gap.

\section{Conclusion}
\label{sec:conclusion}

Our study demonstrates that learning-based registration can achieve competitive anatomical alignment and deformation regularity in longitudinal PSMA PET/CT without time-consuming per-pair deformable optimization. Our framework combines rigid alignment with a full-resolution diffeomorphic network and uses organ labels and PET lesion masks during training to align organs while preserving lesion volume, through an inverse-consistency term, a lesion-Jacobian penalty, and augmentations that mimic the field-of-view and pose differences between scans. Lesion-specific Jacobian regularization substantially reduces biomarker errors with a marginal loss of organ overlap. However, its benefit on unseen subjects is much smaller for lesions that CT does not show, suggesting a limitation of CT-only registration for biomarker preservation. Incorporating PET information or refining network predictions per pair may further improve biomarker preservation.

\acks{We thank the organizers of the Learn2Reg 2026 PSMAReg challenge for preparing the data and evaluating the submissions, and the providers of the PSMA-PET-CT-Lesions dataset~\citep{jeblick2024psma}. We thank Junyu Chen for patiently answering our questions about the challenge. JF is supported by a WASP International Postdoctoral Scholarship from the Knut and Alice Wallenberg Foundation. We are grateful for funding from the National Institute of Child Health and Human Development (R00 HD101553), the National Institute on Aging (R21 AG093037), and the National Center for Research Resources (S10 RR019307, S10 RR023043, S10 RR023401). The project benefited from computational hardware provided by the Massachusetts Life Sciences Center.
}

\section*{Conflicts of Interest}
MH maintains a consulting relationship with Neuro42. Massachusetts General Hospital and Mass General Brigham manage his interests under their conflict-of-interest policies. The other authors declare no conflicts of interest.

\bibliography{references}

\end{document}